\documentclass[aip,jcp,amsmath,amssymb,preprint,floatfix]{revtex4-2}
\usepackage{graphicx}
\usepackage{dcolumn}
\usepackage{bm}
\usepackage[utf8]{inputenc}
\usepackage[T1]{fontenc}
\usepackage{newtxtext,newtxmath}
\usepackage{braket}
\usepackage{float}
\makeatletter
\renewcommand{\bibfont}{\small\@clubpenalty\clubpenalty\labelsep\z@}
\makeatother

\begin{document}
\title{Polariton-Mediated Exciton Transport in a Disordered Medium under Periodic Disorder Quenches}
\author{Dean A. Damon}

\affiliation{Department of Chemistry and Cherry Emerson Center for Scientific Computation, Emory University, Atlanta, Georgia 30322, USA}
\author{Gustavo Aroeira}
\affiliation{Department of Chemistry, Hofstra University, Hempstead, New York, USA}
\author{Raphael F. Ribeiro}
\email{raphael.ribeiro@emory.edu}
\affiliation{Department of Chemistry and Cherry Emerson Center for Scientific Computation, Emory University, Atlanta, Georgia 30322, USA}

\begin{abstract}

The influence of dynamical disorder on exciton–polariton transport remains an important focus in the study of coherent energy propagation in the strong light-matter interaction regime. Here, we investigate ballistic polariton transport under a stochastic disorder protocol in which molecular excitation energies are periodically randomized, with the disorder persistence time governing the disorder dynamics. We show that dynamical disorder suppresses transport relative to static energetic disorder, but find surprising resonances where the suppression is minimized. By examining the contributions of bright-exciton population and light-matter coherence to excitonic transport, we identify key mechanisms underlying disorder-induced transport suppression. In particular, our analytical models reveal that bright-dark scattering and light-matter decoherence exhibit resonant suppression when the disorder persistence time approaches integer multiples of the Rabi period. Numerical simulations corroborate these predictions, demonstrating enhanced preservation of bright population, light-matter coherence, and ballistic transport velocity at these resonances. Our findings reveal how the interplay between dynamical disorder fluctuations and coherent light-matter oscillations can be exploited to control excitonic transport and establish disorder persistence time as a strategy to modulate ballistic propagation in polaritonic systems.

\end{abstract}

\maketitle

\section{Introduction}
\label{sec:intro}

\par Exciton-polaritons (referred to in this text as polaritons) are bosonic quasiparticles that are hybrid states of molecular excitons and discrete photonic states \cite{Zhou2024,Kavokin2010,Myers2018,Khazanov2023,Mandal2023}. These coupled states are typically realized in optical resonators such as Fabry--Pérot microcavities, where the electromagnetic field can be restricted to certain cavity modes \cite{Zhou2024,Lai2013,Peng2017,Yu2018,microcavities-Kavokin}. The cavity can be tuned to resonance with the excitation energy of a molecular system, which enhances the light--matter coupling and allows the photon modes and molecular excitons to hybridize into the upper-polariton (UP) and lower-polariton (LP) branches \cite{Sanvitto2016,Kavokin2010}. Since these new states possess both excitonic and photonic character, they combine some of the most desirable qualities of each, including a low effective mass of $\sim 10^{-4} \ m_e$, the possibility to be selectively excited and controlled, and strong nonlinear interactions \cite{Amo2010, Sanvitto2016,Brichkin2011,Leyder2007,Xu2023}. These properties allow polariton states to exhibit quantum phenomena on a macroscopic scale, which opens the door for polaritons to be used in a variety of applications, including utilizing Bose--Einstein condensation for low-threshold sources of coherent light (lasing) \cite{Deng2010,Imamoglu1996}, the possibility of superfluidity \cite{Kasprzak2006}, and spin switches that would allow ultrafast optical signal processing and the creation of integrated optoelectronic devices \cite{Amo2010,Wada2004,obrien2009}.

\par Realizing efficient optoelectronic devices, as well as more efficient energy harvesting through photovoltaics, requires modifying the energy transport properties of materials on a microscopic scale. There is a broad interest in the modification of energy transport, and exciton-polaritons appear to be a promising medium to realize such devices as they provide a strong enhancement in energy transport over bare excitons, even in disordered systems \cite{Wurdack2021, Khazanov2023, Xu2023, Tibben2023, Xiang-Vibrational, Coles2014, Zhong2016, Zhong2017, Hou2020, Georgiou2018, Wang2021, Wei2021, Lerario2017, Myers2018, Guo2022, Balasubrahmaniyam2023, Ying, Liu2022, Hong2025}. This enhancement has been experimentally realized with transport velocities that can be several orders of magnitude higher than pure excitonic transport \cite{Orgiu2015, Nagarajan2020, Pandya2021, Pandya2022, Hou2020,Balasubrahmaniyam2023, Rozenman2018,Xu2023, Jin2023, Hong2025}. However, measured velocities fall short of what is expected from polaritonic dispersions \cite{Rozenman2018, Pandya2021, Pandya2022, Jin2023, Balasubrahmaniyam2023, Xu2023,Hong2025}, and show that they undergo a transition from ballistic to diffusive transport \cite{Rozenman2018, Pandya2021, Pandya2022}. This suppression of velocity has been ascribed to the effects of disorder and scattering in the polariton states \cite{Sun2022, Gera2022, Gera2022_E, Zeb2022, Sokolovskii2023}, which has been hypothesized to be due to structural or energetic impurities as well as lattice phonons \cite{Xu2023, Hong2025}. Dark states, or molecular states that are not strongly coupled to light (in contrast to "bright" polariton states), have also been proposed to play a role in velocity suppression \cite{Pandya2022, Khazanov2023}. However, in the presence of disorder, dark states become more interesting than just reservoir states due to mixing between the bright and dark manifolds (creating so-called "gray states"), and have been suggested to be a driving force behind measured transport lifetimes being longer than expected polariton lifetimes \cite{Pandya2021, Pandya2022, Rozenman2018, Sokolovskii2023, Jin2023} as well as an important role in coherent transport \cite{Botzung2020, Catuto2025, Gera2022, Ying, Sokolovskii2023, Chng2025, Gonzalez-Ballestero2016, Xiang2019, Zeb2022, Engelhardt2022, Cohn2022}. 

\par Much theoretical work has been done to understand the range and extent of the effects of disorder on exciton-polariton energy transport. This has been done by incorporating different forms of disorder, whether through structural or energetic impurities \cite{Aroeira2023,Aroeira2024, Aroeira2025, Sokolovskii2023, Ribeiro2022, Osipov2023, Zhong2014, Catuto2025, Krupp2025, Chng2025, Suyabatmaz2023, Cohn2022, Catuto2025, Cao2022, Ferreira2022, Tutunnikov2024, Moix2013, Botzung2020, Ying, Zhong2014, Sun2022, Schwennicke2024, Gera2022, Zhou2023, Chen2022}. Static disorder, corresponding to time-independent randomness (inhomogeneous broadening), has been shown to reduce the effective group velocities of polariton states (group velocity renormalization) as well as induce scattering that slows wave packet propagation \cite{Aroeira2023, Aroeira2024, Aroeira2025, Engelhardt2023, Chvez2021, Suyabatmaz2023, Catuto2025, Sun2022, Schwennicke2024, Zhou2023, Chen2022} . While static disorder does predict slower transport velocities that are closer to experimental values, it is widely agreed that dynamic disorder, corresponding to time-dependent fluctuations (homogeneous broadening), is necessary to fully capture the transport velocity in polaritonic media \cite{Aroeira2023, Aroeira2024, Aroeira2025, Hong2025}.

\par To account for these time-dependent fluctuations, some works have incorporated explicit coupling of the system to a structured phonon bath and examined the effects on the spectra and different transport properties \cite{Krupp2025, Blackham2025, Ying, Ferreira2022, Hong2025,Sarkar2026, Xu2023, Li2025}, while others have used  models of classical fluctuations that destroy quantum coherence (such as the Haken-Strobl-Reineker (HSR) model), inducing a ballistic-to-diffusive crossover in more of a white-noise limit \cite{Haken1973,Kenkre1982, Tutunnikov2024, Barford2024, Moix2013}. Models including coupling to phonons find that dynamical fluctuations lead to decreased group velocity \cite{Xu2023,Krupp2025, Ying, Sokolovskii2023, Krupp2025}; however, some models purport enhanced ballistic velocity \cite{Krupp2025,Tutunnikov2026}. This is seemingly corroborated by other works that show that dynamic disorder can provide signatures of motional narrowing in the regime of fast fluctuations \cite{Chen2022, Zhou2023, Catuto2025, Ying2024, Climent2024}, but challenged in experimental settings that show that dynamic fluctuations suppress velocity \cite{Hong2025}. This paradox suggests that there must be a turnover from suppression to enhancement in parameter regimes hitherto unexplored. While some studies have attempted to disentangle the roles of disorder correlation time from disorder strength on polariton linewidth and spectra \cite{Chen2022,Zhou2023}, this interplay has yet to be sufficiently understood for polaritonic energy transport. 

\par In this work, we employ a minimal model of a disordered polaritonic system \cite{Aroeira2023, Aroeira2024} that treats the dynamic disorder as a series of quantum quenches in which the system--bath coupling is implicit in the varying of the molecular site energies with a prescribed persistence time \cite{Cui2023, Chen2022, Zhou2023}. Unlike other methods, this allows us complete control over both disorder strength and correlation time, giving us new resolution into the dynamic effects of disorder while still allowing us to evolve our system with unitary dynamics. 

\par Using our minimal model, we perform quantum dynamics simulations and extract excitonic ballistic velocities as well as bright- and dark-subspace populations. We recover the main features of dynamic disorder that are observed in other models, including overcoming Anderson localization and strong suppression of ballistic velocity due to scattering (dephasing). In addition, we identify a turnover from velocity suppression to enhancement relative to static disorder in the fast fluctuation limit. Strikingly, we also find a strong, non-monotonic transition between the predicted static-limit velocity suppression and the fast-fluctuation velocity enhancement. We explore these trends in terms of an excitonic current-mode analysis that provides intuition into the microscopic mechanisms that govern short-time ballistic velocity in polaritonic systems.

\par In Section \ref{theory}, we describe our model and system in detail and introduce necessary definitions. In Section \ref{results and discussion}, we report our findings on how ballistic energy transport velocity is affected by disorder strength and persistence time, and connect those results to simple analytical models to display the underlying principles responsible for the observed ballistic velocity variation. This provides insight into how polaritonic systems interact with a dynamically disordered environment, as well as key principles to optimize enhancement or suppression of energy transport in polaritonic systems. We provide a summary of our work and conclusions in Section \ref{summary and conclusions}.

\section{Theory}
\label{theory}

\subsection{System Model}

\par We consider a one-excitation photon-matter Hilbert space $\mathcal{H} = \mathcal{H}_C \oplus \mathcal{H}_M$ with photon modes denoted by $\ket{q} \in \mathcal{H}_C$ and matter site excitations by $\ket{n} \in \mathcal{H}_M$, such that a general state can be written as 
\begin{align}
    \ket{\psi} = \sum_q A_q \ket{q} + \sum_n B_n \ket{n},
\end{align}
with the photon and matter amplitude coefficients given by $A_q$ and $B_n \in \mathbb{C}$ respectively. The projectors onto the photon and matter subspaces are given as
\begin{align}
    P_C = \sum_q \ket{q} \bra{q} \ : \mathcal{H} \rightarrow \mathcal{H}_C \ , \hspace{1cm} P_M = \sum_n \ket{n} \bra{n} \ : \mathcal{H} \rightarrow \mathcal{H}_M,
\end{align}

\par For our model, we consider a one-dimensional chain of two-level molecular sites within a Fabry--Pérot like, cuboid microcavity with short $y$ and $z$ dimensions where the sites are arranged along the long $x$ dimension with spacing $a$ between each site. We assume that the intermolecular interactions are weak enough such that the energy transfer between sites occurs on a time scale much longer than that probed in our simulations, allowing us to ignore intersite coupling. Thus, the molecular sector of the Hamiltonian can be given as
\begin{align}
    \hat{H}_M = \sum_{n=1}^{N_M} E_n \ket{n}\bra{n},
\end{align}
where $N_M$ is the total number of sites and $E_n$ is the excitation energy of site $n$.

\par We provide a quantum, multimode description of the electromagnetic field within the cavity to ensure proper transport behavior \cite{Aroeira2023, Engelhardt2023}, and impose periodic boundary conditions along the $x$ direction and Dirichlet boundary conditions along the $y$ and $z$ directions. This constrains the wave vectors to $\vec{k} = \left( 2\pi m_x /L_x \ ,\ \pi m_y/L_y \ , \ \pi m_z/L_z \right)$, where $L_x$, $L_y$, and $L_z$ are the cavity lengths along the respective axes, $m_x$ is an integer, and $m_y$ and $m_z$ are natural numbers. Along the short $y$ and $z$ axes, the geometry can be chosen such that the energy difference between adjacent bands can be sufficiently large to consider only the lowest band ($m_y=m_z=1$) \cite{Aroeira2023, Aroeira2024}. This allows us to define $q \equiv k_x$ and $q_0 \equiv \sqrt{k_y^2+k_z^2}$ such that the photonic sector of the Hamiltonian is given by
\begin{align}
    \hat{H}_L = \sum_q \hbar \omega_q \ket{q}\bra{q},
\end{align}
where $\omega_q = \frac{c}{\sqrt{\varepsilon_r}} \sqrt{q_0^2+q^2}$ is the frequency of the $q$th photon mode and $\varepsilon_r$ is the relative permittivity of the intracavity medium.

\par The coupling between light and matter, within the rotating wave approximation, can be represented by the map
\begin{align}
    G: \mathcal{H}_C \rightarrow \mathcal{H}_M, \hspace{0.5cm} G = \sum_{n,q} g_{nq} \ket{n} \bra{q},
    \label{G}
\end{align}
with $g_{nq}$ being the gauge-dependent coupling constant.
The light--matter interaction portion of the Hamiltonian is given by
\begin{align}
    \hat{H}_{LM} = G + G^\dagger.
\end{align}
\par The full Hamiltonian for the polaritonic system is then 
\begin{align}
    \hat{H} = \hat{H}_M + \hat{H}_L + \hat{H}_{LM}.
\end{align}
\par Dynamic disorder is introduced through a periodic disorder renewal protocol in which the molecular excitation energies $E_n$ are piecewise constant in time,
\begin{align}
    E_n(t) = E_M + \xi_{n,j} \hspace{.5cm} \mathrm{for} \  t \in \left[ j\tau, (j+1)\tau \right),
\end{align}
where $\xi_{n,j} \sim \mathcal{N}(0,\sigma_M^2)$ are independent identically distributed random variables defined at each matter site $n$ and time interval $j = 0, 1,2,...$. Here $E_M$ is the mean molecular excitation energy, $\sigma_M$ is the energetic disorder standard deviation, and $\tau$ is the disorder persistence time. This gives a disordered energy landscape that is periodically resampled at every $\tau$.

\par Thus the Hamiltonian is given by a piecewise constant $\hat{H}(t) = \hat{H}_j$ for $t \in [j\tau, (j+1)\tau)$, therefore 
\begin{align}
    \ket{\Psi(t_{j+1})} = \hat{U}_j(\tau) \ket{\Psi(t_j)}, \hspace{.7cm}t_j = j\tau, \hspace{.7cm} \hat{U}_j(\tau) = e^{-i\hat{H}_j\tau / \hbar},
\end{align}
and after $J$ total intervals,
\begin{align}
    \ket{\psi(t_J)} = \mathcal{T}\left[ \prod_{j=0}^{J-1} \hat{U}_j(\tau) \right] \ket{\psi(0)}, \hspace{1cm} t_J=J\tau,
    \label{time-evolution}
\end{align}
where $\mathcal{T}[\cdot]$ represents the time-ordering operator.

\subsection{Transport observables}
\label{transport observales}

\par To quantify the excitonic spread, we define the excitonic second moment operator 
\begin{align}
    X_2 = \sum_n r_n^2 \ket{n} \bra{n}, \hspace{1cm} r_n = x_n - x_0
\end{align}
where $x_0$ is the initial excitonic position. We also define the molecular population of a pure state
\begin{align}
    p_M(t) = \mathrm{Tr}[P_M \rho(t)] = \sum_n |B_n(t)|^2,
\end{align}
the matter second moment
\begin{align}
    M_2(t) = \mathrm{Tr}[X_2 P_M\rho(t) P_M] =\sum_n r_n^2 |B_n(t)|^2 ,
\end{align}
and the molecular-conditioned excitonic mean-squared displacement
\begin{align}
    R^2(t) = \frac{M_2(t)}{p_M(t)},
    \label{R^2(t)}
\end{align}
where $\rho(t) = \ket{\psi(t)} \bra{\psi(t)}$. The excitonic root mean-squared displacement is then $R(t) = \sqrt{R^2(t)}$.

\par We define the excitonic spread current as 
\begin{align}
    J_R(t) = \frac{dR^2(t)}{dt}
    \label{exciton current}
\end{align}
so that the instantaneous excitonic spread velocity is
\begin{align}
    v_R(t) = \frac{dR(t)}{dt} = \frac{J_R(t)}{2 R(t)}.
    \label{velocity from current}
\end{align}
During the ballistic propagation interval, the envelope of the mean-squared excitonic spread is $R(t) = \int_0^t v_R(t')dt' \simeq v_bt + R_0$, where $v_b$ is the effective ballistic velocity over time $t$.

\par To analyze the behavior of $v_b$ in systems with different disorder strength and persistence time, it is useful to decompose the matter Hilbert space into its instantaneous bright and dark sectors \cite{}. In the presence of disorder, these sectors can be constructed from the singular value decomposition (SVD) of the light--matter interaction matrix $G(t)$ (Eq. \ref{G}): $G(t) = U_r(t)\ \Sigma_r(t) \ V_r^\dagger(t)$, where $r$ is the rank of $G(t)$ and $\Sigma_r(t)$ is the diagonal matrix of its nonzero singular values. The columns of $U_r(t)$ form an orthonormal basis for the matter bright subspace, while the columns of $V_r(t)$ define the corresponding linear combinations of photonic modes. Each singular value gives the coupling strength between a bright molecular mode and its associated photonic combination. Since $r$ cannot exceed the number of photonic modes, the bright subspace is substantially smaller than the matter Hilbert space as the number of excitonic modes is much greater than the number of photonic. The SVD therefore provides a reduced, exact representation for the light--matter interaction.

This decomposition isolates the bright-channel contribution to
light--matter population exchange. Under the Hamiltonian dynamics
considered here, the total molecular probability obeys
\begin{align}
    \dot{p}_M(t)
    &=
    \frac{2}{\hbar}Q_{LM}(t)
    =
    \frac{2}{\hbar}
    \operatorname{Im}\!\left[
        \bra{\psi_M(t)}G(t)\ket{\psi_C(t)}
    \right]
    \nonumber\\
    &=
    \frac{2}{\hbar}
    \operatorname{Im}\!\left[
        \bra{\psi_B(t)}\Sigma_r(t)\ket{\psi_A(t)}
    \right],
    \label{pM dot}
\end{align}
where $\ket{\psi_B(t)}=U_r^\dagger(t)\ket{\psi_M(t)}$
and $\ket{\psi_A(t)}=V_r^\dagger(t)\ket{\psi_C(t)}$
are the amplitudes in the bright molecular and active photonic
bases, respectively. Thus, $Q_{LM}(t)$ determines the net population
flow between the molecular and photonic sectors. Note that only the bright molecular amplitudes contribute directly to this exchange.

\par Equation (\ref{pM dot}) identifies $Q_{LM}(t)$ as the
coupling-weighted imaginary part of the light--matter coherence,
which governs population exchange between the molecular and
photonic sectors. As we show later, for the purely excitonic initial conditions with vanishing average momentum, $Q_{LM}(t)$ provides
a phase-sensitive probe of light--matter coherence in the dynamics, and its oscillatory behavior and envelope can be employed to track coherent Rabi exchange and its damping. 
\par Because $Q_{LM}(t)$ also depends on the bright molecular
and photonic populations, we introduce the population-normalized
quantity
\begin{equation}
    q_N(t)
    =
    \frac{Q_{LM}(t)}{\sqrt{p_A(t)p_B(t)}},
    \label{eq:qN}
\end{equation}
defined when $p_A(t)p_B(t)>0$, where
$p_A(t)=\braket{\psi_A(t)|\psi_A(t)}$.
The Cauchy--Schwarz inequality, together with the spectral-norm
bound \cite{HornJohnson2013}, gives
\begin{equation}
    |Q_{LM}(t)|
    \leq
    s_{\max}(t)\sqrt{p_A(t)p_B(t)},
    \label{eq:QLM-bound}
\end{equation}
where $s_{\max}(t)$ is the largest singular value of $G(t)$.
Thus, $q_N(t)$ has units of energy and satisfies
\begin{equation}
    -s_{\max}(t)\leq q_N(t)\leq s_{\max}(t).
\end{equation}
This normalization removes the overall population factor of $Q_{LM}(t)$
while retaining sensitivity to relative phases and the
distribution of excitation among the coupled channels. Analyzing $q_N(t)$ and bright and dark excitonic populations therefore helps distinguish population
redistribution from changes in coherent light--matter
exchange as the disorder strength and persistence time
are varied.

\subsection{Numerical Methods}

\par We perform numerical quantum dynamics simulations beginning with a centered initial excitonic wave packet
\begin{align}
    \ket{\psi(0)} = \frac{1}{Z} \sum_n^{N_M} e^{-\frac{\left( x_n-\frac{1}{2}N_Ma \right)^2}{4\sigma_x^2}} \ket{n},
\end{align}
 where $\sigma_x = 120$ nm is the initial width of the wave packet, and $Z$ is the normalization factor. All simulations use the total number of molecular sites as $N_M=5000$ with intersite distance as $a = 10$ nm, and $E_M = 2.00$ eV. We use a total number of photon modes $N_C = 209$ as necessary to reach convergence for the transport behavior (details given in SI). The minimum photon frequency is resonant with $E_M$, and the maximum cavity frequency is $2.5$ eV.
\par We model the light--matter interaction in the Coulomb gauge, with the coupling constant given by 
\begin{align}
    g_{nq} = \frac{i \Omega_R}{2} \sqrt{\frac{E_n}{N_M \hbar \omega_q}} e^{iqx_n},
\end{align}
where $\Omega_R = |\mathbf{\mu}| \sqrt{2\hbar \omega_0 \rho / ( \varepsilon_0 \varepsilon_r) }$ is the Rabi splitting energy, $\varepsilon_0$ is the vacuum permittivity, and $\rho = N_M/(L_xL_yL_z)$. For simplicity, we assume all dipoles are aligned. We set $\varepsilon_r = 3$ as a representative value for organic microcavities \cite{}, set the Rabi splitting energy to $\Omega_R = 0.1$ eV, and choose $L_y = 0.2$ $\mu$m and $L_z = 0.4$ $\mu$m so that only the $m_y = m_z = 1$ band is retained.
\par We propagate the initial state using Eq. (\ref{time-evolution}). The numerical time-evolution is performed utilizing the Krylov subspace method to approximate the function of the matrix exponential $\exp{[-i\hat{H}(t-t_0)/\hbar]}$ acting on state $\ket{\psi(t_0)}$. This is executed using the exponentiate function from \textsc{KrylovKit.jl} \cite{haegeman_krylovkit_2024}. Convergence analysis and other details are provided in the Supporting Information.

\begin{figure}
    \centering
    \includegraphics[width=.75\linewidth]{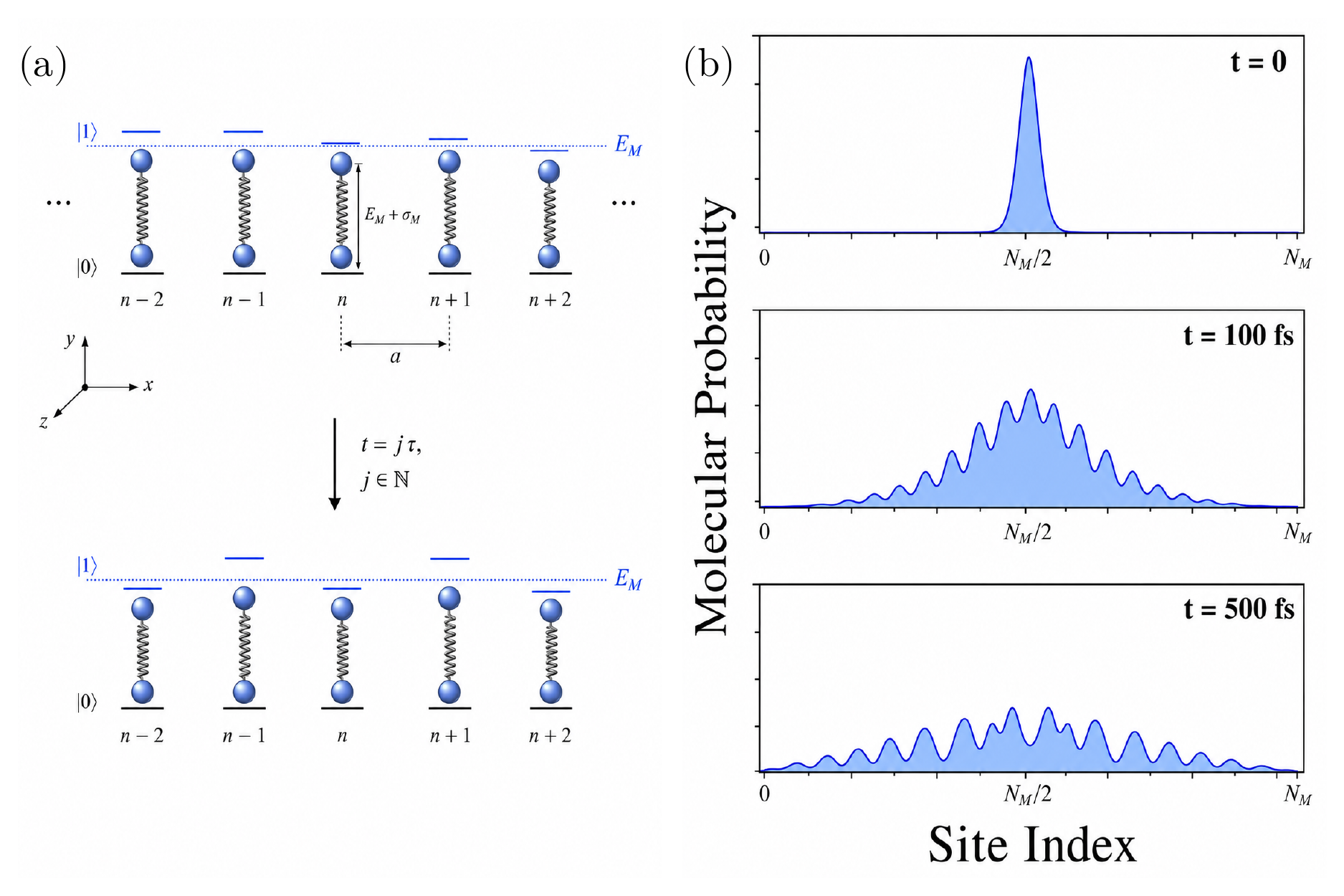}
    \caption{(a) Schematic of the periodic disorder renewal protocol on a polaritonic wire. (b) Schematic of time-propagation of an initial  centered, molecular wave packet.}
    \label{fig:Schematic}
\end{figure}

\par At each time-step of the simulation, we compute the excitonic probability $p_M(t)$ and the root mean-squared displacement $R(t)$, as well as the bright state population $p_B(t)$, dark state population $p_D(t)$, photonic population $p_\mathrm{ph}(t)$, and the population-normalized light--matter coherence quadrature $q_N(t)$. Figures \ref{fig:DecayRates} and \ref{fig:Prob & Coherence} use the absolute value of $q_N(t)$. Further details about the numerical methods are given in the Supporting Information. 

\par Average values for all observables are computed over $100$ disorder realizations. In Fig. \ref{fig:velo_tau}, the effective ballistic velocity is the slope of a 
least-squares fit to the ensemble average $R(t)$ over the ballistic range. The ballistic range for our system was determined to be from $0-400$ fs (details given in SI) and all ballistic velocities reported are from linear fits with $R^2>0.95$.  Note that there are several types of averaging represented: $\mathbb{E}[f]$ denotes the ensemble average of random variable $f$ over the disorder space, which is distinct from $\braket{f}$, which represents the quantum expectation value of $f$.
\par Simulations were performed using Julia in a \textsc{PolaritonDynamic.jl} \cite{PolaritonDynamic} module of our \textsc{PolaritonicSystems.jl} package \cite{PolaritonicSystems, Aroeira2023} and may be accessed through our research group's GitHub page. Random numbers were generated from the \textsc{Distributions.jl} package \cite{Besanon2021} and \textsc{Makie.jl} was employed to produce all figures \cite{Danisch2021}.

\section{Results and Discussion}
\label{results and discussion}

\par
\begin{figure}[H]
    \centering
    \includegraphics[width=0.75\textwidth]{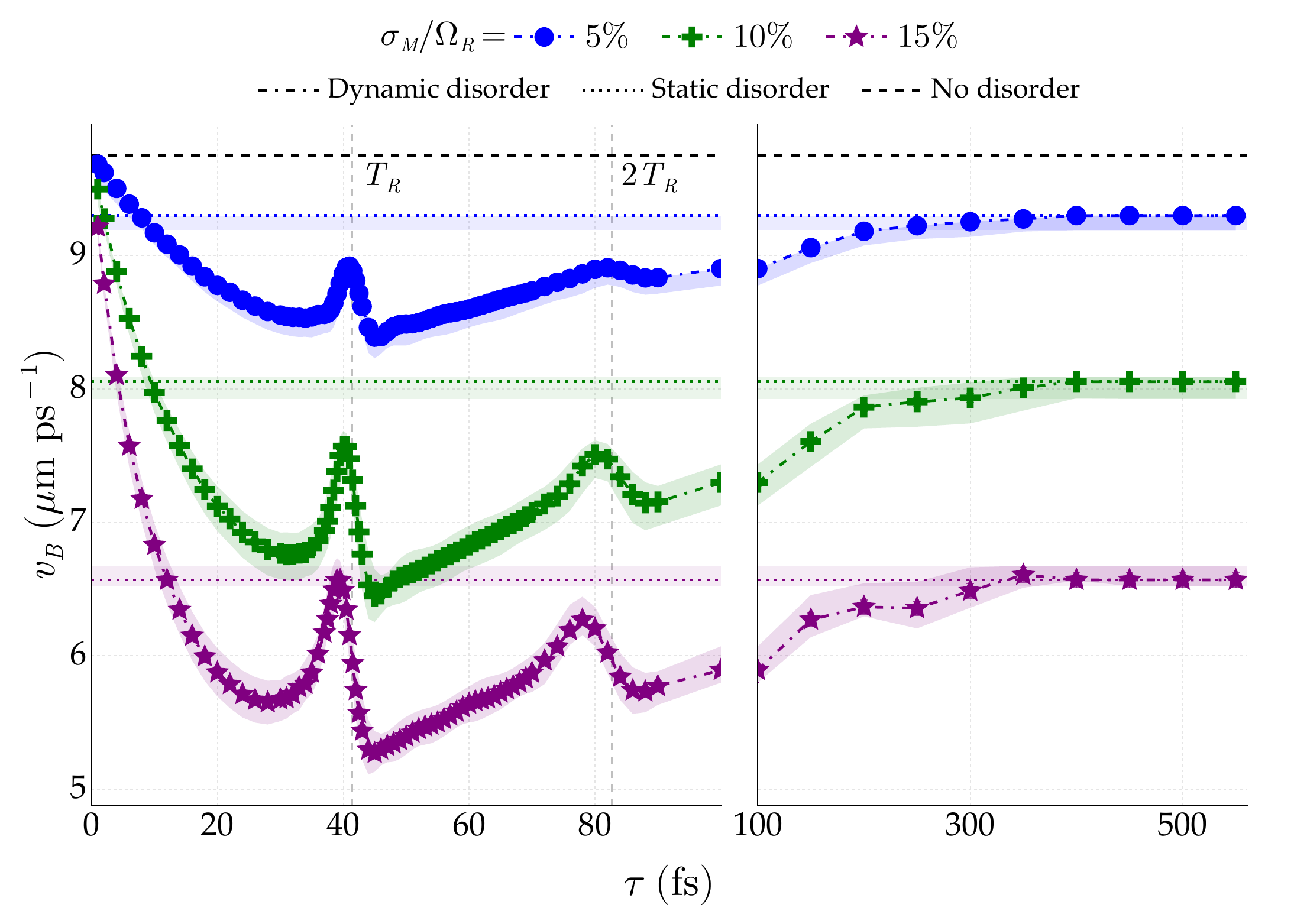}
    \caption{Ballistic velocity as a function of disorder persistence time, $\tau$, with disorder strengths given as $\sigma_M/\Omega_R= 5\%$, $10\%$, and $15\%$. The colored, horizontal dotted lines show the ballistic velocity computed with only static disorder, color-matched to the dynamic-disorder curve of the same disorder strength.  The black dashed line is the velocity for a system without disorder. The vertical dashed lines show $T_R$ and $2T_R$ for a disorder-free system. All data was computed using simulations averaged over 100 realizations with a system size of $N_M = 5000$ molecules and Rabi splitting energy of $\Omega_R = 0.1$ eV, with the cavity at zero detuning with a photon energy cutoff of $2.5$ eV. Shaded regions indicate the sensitivity of the extracted ballistic velocity to the fitting interval (350, 400, and 450 fs endpoints), while error bars represent realization-based $95\%$ confidence intervals for the central estimate obtained using the 400 fs fitting endpoint.}
    \label{fig:velo_tau}
\end{figure}

 Figure \ref{fig:velo_tau} shows the short-time effective excitonic ballistic velocity for variable disorder strength and persistence time $\tau$. As expected, at the largest values of $\tau$ considered in Fig. \ref{fig:velo_tau}, the effective velocities approach the corresponding static-disorder results. Reducing $\tau$ from this quasi-static regime generally lowers the short-time effective velocity, except when $\tau$ approaches zero. This overall ballistic velocity suppression is consistent with previous theoretical and experimental works \cite{Xu2023, Balasubrahmaniyam2023, Chng2025, Krupp2025, Ying, Tutunnikov2026, Sarkar2026}.

\par At the shortest persistence times where $\tau \rightarrow 0 $, the velocities instead approach the zero-disorder result, consistent with motional narrowing in the fast-fluctuation limit \cite{rips1993stochastic, Tutunnikov2026}. This is easily seen by viewing the time-evolution in the $\tau \rightarrow 0$ limit as a product of short-time piecewise propagators. To leading order in $\tau$, the effective time-evolution operator is governed by the time-averaged Hamiltonian. Because the molecular energetic disorder is given by an independent, zero-mean normal distribution, this averaged Hamiltonian approaches the disorder-free Hamiltonian. Thus, interactions with a sufficiently fast random environment can bring ballistic transport into the disorder-free limit\cite{Fujii2010,Majeed2021,Chaudhry2016,Fischer2001,Tutunnikov2024}.
\par Between the fast fluctuation and quasi-static limits, Fig. \ref{fig:velo_tau} exhibits two local maxima in ballistic velocity at $\tau \approx T_R$ and $2T_R$, where $T_R$ is the Rabi period $T_R = 2\pi\hbar/\Omega_R$. These features show that regular disorder renewal commensurate with the coherent light--matter dynamics preserve transport to a greater extent over the ballistic range. We address the physical mechanism underlying this effect in great detail next.

\subsection{Theoretical analysis} 
\subsubsection{Current-mode decomposition}
\par To mathematically analyze the cause of the  resonant features in Fig. \ref{fig:velo_tau}, we examine below the impact of our dynamical disorder protocol on the excitonic spread current $J_R(t)$ given by Eq. (\ref{exciton current}). 
\par Ignoring the cross correlation of $M_{2,\alpha}(t)$ and $p_{M,\alpha}(t)$, we define the ensemble average second-moment operator over disorder realizations $\alpha$
\begin{align}
    \overline{R}^2(t) = \frac{\mathbb{E}[M_{2,\alpha}(t)]}{\mathbb{E}[p_{M,\alpha}(t)]}, \hspace{1cm} \overline{p}_M(t)= \mathbb{E}[p_{M,\alpha}(t)],
\end{align}
and the centered molecular second-moment operator
\begin{align}
    \overline{X}_R(t) = X_2 - \overline{R}^2(t)P_M.
\end{align}
\par For the disorder averaged state $\overline{\rho}(t) = \mathbb{E}[\rho_\alpha(t)]$, the expression for the average excitonic current can be written as 
\begin{align}
    \overline{J}_R(t) \equiv \frac{d\overline{R}^2(t)}{dt} = \frac{2}{\hbar \overline{p}_M(t)} \mathrm{Im}\left( \mathrm{Tr}_M [\overline{X}_R(t) G \overline{\rho}_{CM}(t)] \right),
\end{align}
where $\mathrm{Tr}_M$ is the trace over molecular states, $\overline{\rho}_{CM}(t) = P_C \overline{\rho}(t) P_M$, and the light--matter coupling differences between realizations are found to be small such that $G_\alpha \approx G$ for all $\alpha$. 

\par Using the decomposition of the matter Hilbert space into bright and dark subspaces obtained from the SVD of the light--matter coupling map (Sec. \ref{transport observales}), we separate $\overline{J}_R(t)$ into bright exciton-photon current and dark exciton-photon current. Assuming that the dark sector phases are sufficiently dispersed such that the ensemble averaged photon-dark coherence is weak, we can approximate the exciton spread current as
\begin{align}
    \overline{J}_R(t) \simeq \overline{J}_{CB}(t) = \frac{2}{\hbar \overline{p}_M(t)} \mathrm{Im} \left( \mathrm{Tr}_B[K_R(t) \overline{\rho}_{CB}(t)] \right),  \hspace{1cm} K_R(t)= P_B \overline{X}_R(t) P_B G \label{current matrix formalism}
\end{align}
where $\overline{J}_{CB}(t)$ is the photon--bright exciton current, $\mathrm{Tr}_B$ is the trace over the bright subspace, $P_B$ is the projector onto the bright states, $\overline{\rho}_{CB} = P_C\overline{\rho} P_B $, and $K_R(t)$ is denoted the active current operator. This operator is obtained by composing the photon--bright exciton coupling $G$ with the bright subspace projection of the centered molecular displacement $P_B \overline{X}_R(t) P_B$, and therefore identifies the photon--bright couplings that actively contribute to the growth of $\overline{R}(t)$.

\par To resolve the effective matter current into independent transport channels, we perform a separate singular value decomposition of the active current operator,
\begin{align}
    K_R(t) = \sum_l s_l(t) \ket{b_l(t)} \bra{c_l(t)}.
\end{align}
The singular vectors define paired photon $\{ \ket{c_l(t)} \}$ and bright molecular $\{ \ket{b_l(t)} \}$ current modes, while the singular values  $s_l(t)$ quantify the strength with which each pair contributes to the exciton current. In this current-SVD basis, it follows that 
\begin{align}
    \overline{J}_R(t) \approx \sum_l \frac{2 s_l(t)}{\hbar \overline{p}_M(t)}\text{Im}~\braket{c_l(t)|\overline{\rho}|b_l(t)}.
\end{align}
\par We define the photon and bright populations for the $l$th current-mode as $p_{C,l}(t) = \bra{c_l(t)}\overline{\rho}(t)\ket{c_l(t)}$ and $p_{B,l}(t) = \bra{b_l(t)}\overline{\rho}(t) \ket{b_l(t)}$ and the corresponding bright-photon coherence as $\chi_l(t) = \bra{c_l(t)}\overline{\rho}(t) \ket{b_l(t)}$. For $p_{C,l}(t)p_{B,l}(t)>0 $, we identify 
\begin{align}
    q_l(t) = \frac{\mathrm{Im} \ \chi_l(t) }{\sqrt{p_{C,l}(t) p_{B,l}(t)}}  
    \label{ql}
\end{align}
as the current-carrying quadrature of the normalized light--matter coherence as in Eq. (\ref{eq:qN}). If either population vanishes, $\chi_l(t) = 0$ and the corresponding contribution to the current also vanishes. 
\par We define
\begin{align}
    h_{C,l}(t) = \frac{p_{C,l}(t)} {p_{A,l}(t)}, \hspace{.5cm} h_{B,l}(t) = \frac{p_{B,l}(t)}{ p_{A,l}(t)}, \hspace{.5cm} p_{A,l}(t) = p_{C,l}(t) + p_{B,l}(t) \label{hopfield fractions},
\end{align}
as instantaneous modal population fractions and the total active population, respectively. Therefore, the contribution of each current mode to the exciton current can be factorized as 
\begin{align}
    \overline{J}_{R,l}(t) = \frac{2 s_l(t)}{\hbar} &\sqrt{\frac{h_{C,l}(t)}{h_{B,l}(t)}} \ q_l(t) \ f_{B,l}(t), \label{factorized current} \hspace{1.5cm}
    f_{B,l}(t) = \frac{p_{B,l}(t)}{\overline{p}_M(t)}.
\end{align}
This decomposition separates $\overline{J}_{R,l}$ into a product of the channel strength $s_l$, a phase-coherent current quadrature, and the bright population. 
\par The photon and bright components of the current-carrying polaritonic modes equilibrate on the Rabi timescale, while the dynamic, disorder-induced coherence decay and bright--dark population relaxation occur on longer timescales. Averaging over the fast Rabi oscillations gives $h_{C,l}(t) \simeq \overline{h}_{C,l} $ and $h_{B,l}(t) \simeq \overline{h}_{B,l} $, where changes in $\overline{h}_{C,l} $ and $\overline{h}_{B,l} $ across the ballistic time window are absorbed into the slowly varying prefactor
\begin{align}
    \mathcal{J}_l(t;\tau) = \frac{2 s_l(t;\tau)}{\hbar} \sqrt{\frac{\overline{h}_{C,l}}{\overline{h}_{B,l}}},
\end{align}
which encodes the current strength $s_l$  and the approximately fixed (Rabi-averaged) Hopfield composition.
\par As we show in the Supporting Information, the exact exciton current can be approximated by an effective current-mode. This current reduction  (\ref{current matrix formalism}) leads to the following expression for the envelope of the exciton spread current:
\begin{align}
    \overline{J}_{R}^{\mathrm{env}}(t;\tau) \simeq \mathcal{J}_\mathrm{eff}(t;\tau) \ q_\mathrm{eff}(t;\tau) \ f_{B,\mathrm{eff}}(t;\tau), \label{factorized current final}
\end{align}
where $\mathcal{J}_\mathrm{eff}$, $q_{\mathrm{eff}}$ and $f_{B,\mathrm{eff}}$ correspond to quantities evaluated for the effective mode. Equation (\ref{factorized current final}) is then a Rabi-averaged, effective current-mode approximation to the exciton spread current and is an essential result of this work. It shows that the light--matter disorder averaged transport channel is controlled by the phase coherence of the bright-photon current and the total polariton population.

\par In the ballistic transport regime, $\overline{J}_R^{\mathrm{env}}(t;\tau)$ is related to the ballistic velocity through Eq. (\ref{velocity from current}), thus, ignoring time-dependent fluctuations of $v_R(t)$,
\begin{align}
    \overline{J}_R^{\mathrm{env}}(t;\tau) &\simeq 2\left( v_b t + R_0 \right) v_b \nonumber \\
    &\approx 2v_b ^2 t, ~~~~~ R_0 \ll v_b t.
    \label{current to ballistic}
\end{align}

This relationship establishes a direct connection between the excitonic spread current and the ballistic velocity. In the ballistic regime, where \(R(t)\approx R_0+v_b t\), Eq. (\ref{current to ballistic}) shows that the current grows approximately linearly with time, with a slope proportional to \(v_b^2\). Thus, a reduction in the spread current corresponds to a reduced ballistic velocity under this approximation. Since the current can be decomposed into contributions from the effective bright-exciton population fraction \(f_{B,\mathrm{eff}}(t;\tau)\) and light–matter coherence \(q_{\mathrm{eff}}(t;\tau)\), the disorder-induced suppression of \(v_b\) (Fig. \ref{fig:velo_tau}) can be understood in terms of the loss of bright population and light–matter coherence.

As we show in the following subsections, through elementary models, this simple framework provides a complete rationalization of the resonance behavior observed in Fig. \ref{fig:velo_tau}.

\subsubsection{Phase Relaxation}
\label{Phase Relaxation subsection}
\par The normalized current quadrature $q_\mathrm{eff}$ measures the phase quality of the current-carrying photon--bright coherence. A two-level light--matter dephasing model employing our disorder protocol can be used to approximate $q_\mathrm{eff}$ and estimates its stroboscopic contraction as
\begin{align}
    q_\mathrm{eff}(t_{j+1};\tau) \simeq \Lambda_{LM}(\tau) q_\mathrm{eff}(t_j;\tau),  
\end{align}
where $\Lambda_{LM}$ is the contraction factor.
\par In the weak-disorder limit, we show in the Supporting Information that the light--matter coherence decay rate has the form $ \tilde{\Gamma}_{LM}(\tau) = -(1/\tau) \mathrm{ln} |\Lambda_{LM}(\tau) | $, where 
\begin{align}
    \tilde{\Gamma}_{LM}(\tau) \simeq \frac{\sigma_\parallel^2}{\Omega_R^2 \tau} \left[ 1-\cos\left( \frac{\Omega_R \tau}{\hbar} \right) \right] = \frac{2 \sigma_{\parallel}^2}{\Omega_R^2 \tau} \sin^2 \left( \frac{\Omega_R \tau}{2 \hbar} \right), 
    \label{Gamma LM} 
\end{align}
where $\sigma_\parallel^2$ is the disorder-induced mean-squared bright exciton frequency fluctuation, leading to dephasing and decoherence within the bright manifold.
\par The time-dependent kernel $\sin^2\left(\Omega_R\tau / 2\hbar\right)/\tau$ gives zeros at $\tau = nT_R$ where $n \in \mathbb{N}$, producing a suppression of light--matter dephasing at these persistence times. This produces a resonance condition that maximally preserves $q_{\mathrm{eff}}$.

\subsubsection{Polariton Relaxation} 
\label{Pol. Relaxation subsection}
\par The active bright fraction $f_{B,\mathrm{eff}}$ is depleted when bright population is transferred into the dark molecular reservoir. A simple bright--dark population kinetic model (see Supporting Information) gives
\begin{align}
    p_{B,\mathrm{eff}}(t_{j+1}) \simeq [1-W_{B \rightarrow D,\mathrm{eff}}(\tau)] p_{B,\mathrm{eff}}(t_j) + W_{D \rightarrow B ,\mathrm{eff}}(\tau) p_{D,\mathrm{eff}}(t_j),
\end{align}
where $W_{\alpha\rightarrow \beta,\mathrm{eff}}$ is an effective transition rate from $\alpha$ to $\beta$, and therefore the population relaxation rate is 
\begin{align}
    \tilde{\Gamma}_{B}(\tau) = - \frac{1}{\tau} \mathrm{ln} [1-W_{B\rightarrow D,\mathrm{eff}}(\tau) - W_{D \rightarrow B, \mathrm{eff}}(\tau)].
\end{align}
In the rank-one, nearly resonant (weak disorder) bright--dark transition-kernel limit, we show in the Supporting Information that the transition rate is
\begin{align}
    k_{B\rightarrow D,\mathrm{eff}}(\tau) \simeq \frac{4\sigma_\perp^2}{\Omega_R^2 \tau} \sin^2 \left( \frac{\Omega_R \tau}{2\hbar} \right)
    \label{dark state transistion rate},
\end{align}
where $\sigma_\perp^2$ is corresponds to the fluctuations that couple bright states to dark states, enabling population relaxation. Here, we see that the same time-dependent kernel that dictates light--matter decoherence in Eq. (\ref{Gamma LM}) appears also in the bright exciton relaxation rate (Eq. \ref{dark state transistion rate}). Both processes are maximally suppressed when $\tau = nT_R$. This condition preserves both $q_\mathrm{eff}$ and $f_{B,\mathrm{eff}}$ and favors ballistic transport. 

\subsubsection{Velocity Decay}

\par In the previous sections (\ref{Pol. Relaxation subsection} and \ref{Phase Relaxation subsection}), we show that in simple analytical models, both $q_\mathrm{eff}$ and $f_{B,\mathrm{eff}}$ follow an exponential decay with rates given by (\ref{Gamma LM}) and (\ref{dark state transistion rate}), respectively. Because the time-dependence of the excitonic spread current is controlled by these two factors (Eq. \ref{factorized current final}), this indicates that $\overline{J}_R^{\mathrm{env}}(t)$ also decays exponentially. Since the instantaneous spread velocity is directly proportional to the excitonic spread current and inversely proportional to the spatial extent (Eq. \ref{velocity from current}), a decaying current leads to a corresponding decay of the transport velocity as the excitonic wavepacket expands. Assuming that the dominant time-dependent behavior of the spread velocity is dominated by the current, the excitonic velocity should follow a similar decay law: 
\begin{align}
    v_R(t) = v_0 e^{-\gamma_v t},
    \label{v decay}
\end{align}
where $v_0$ is an initial effective excitonic velocity and $\gamma_v$ is the velocity decay rate and should be correlated with $\Gamma_{LM}$ and $~\Gamma_B$.

\subsection{Numerical analysis of transport decay}

\par To compare the coherence and population factors of the exciton spread current directly with transport, we quantify light–matter coherence and the bright-exciton fraction over a time interval $I$ using the following time-averaged measures:
\begin{align}
    C_I(\tau) &= \frac{1}{N_t(I)} \sum_{t_n \in I}\left| \mathbb{E} [q_{N,\alpha}(t_n;\tau)]\right|, \label{time-averaged coherence}\\
    B_I(\tau) &= \frac{1}{N_t(I)} \sum_{t_n \in I} \mathbb{E} \left[ \frac{p_{B,\alpha}(t_n;\tau)}{p_{M,\alpha}(t_n;\tau)} \right],\label{time-averaged bright population}
\end{align}
The coherence terms $q_{N,\alpha}(t_n;\tau)$ are averaged over realizations before taking their magnitude, and the bright fraction is computed within each realization before ensemble averaging. Note that $q_{N,\alpha}$ is a measurement of the total light--matter coherence, and is not the same as $q_\mathrm{eff}$, which is the light--matter coherence of the spatially-weighted effective current mode. While they are not the same quantity, they are both constructed from the molecular-photonic coherence matrix such that if the dominant effect of dynamical disorder is to introduce an approximately common dephasing envelope across the relevant molecular-photonic coherences, this envelope is preserved under the current-mode transformation. Consequently, the decay of individual current-mode coherences is expected to follow the same characteristic rate as the light--matter coherence even as there will be quantitative differences. Tracking $q_N$ gives us an intuitive and interpretable measure of the coherence quality. 

\par
\begin{figure}
    \centering
    \includegraphics[width=.75\linewidth]{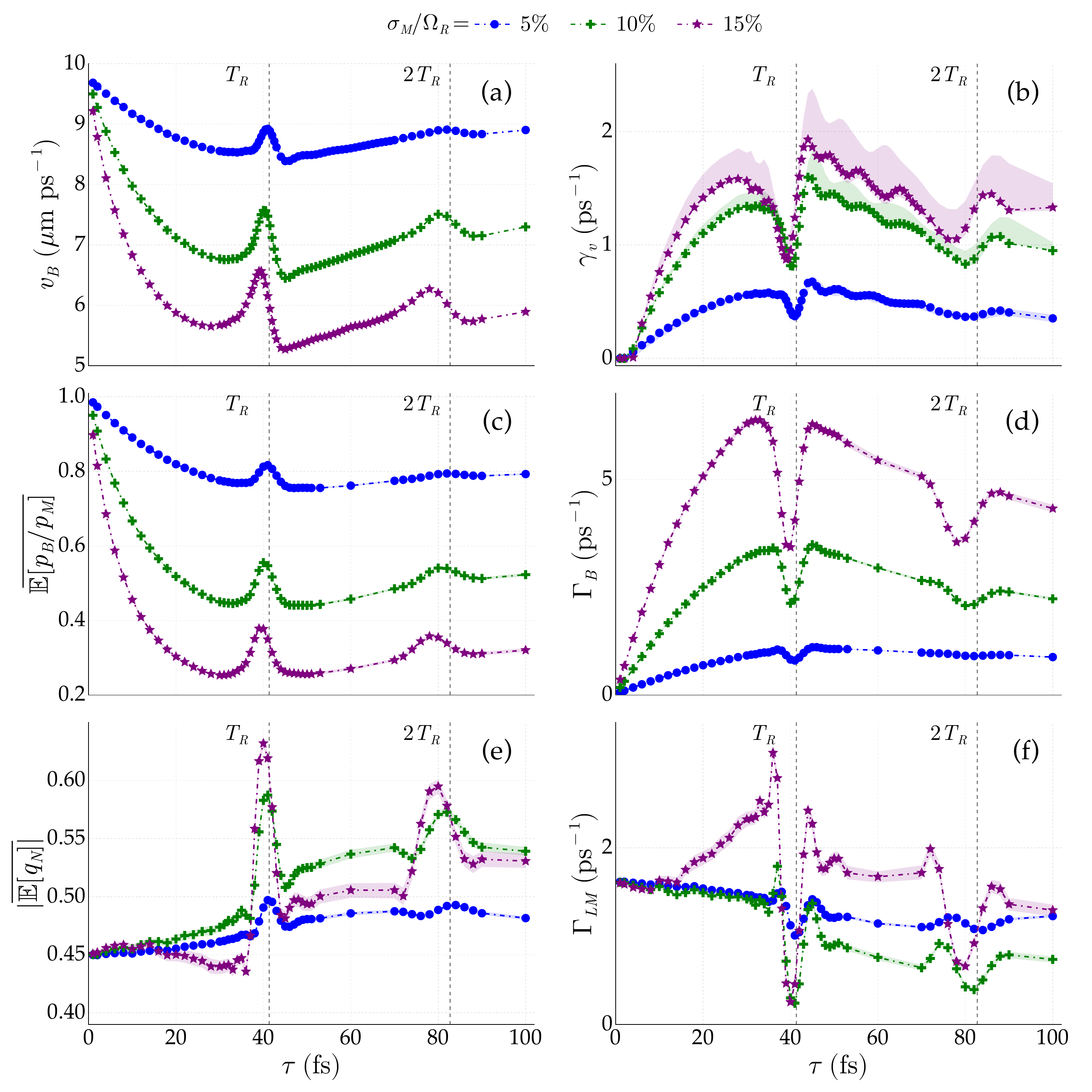}
    \caption{(a) is the ballistic velocity as seen in Fig. \ref{fig:velo_tau}. Panel (b) shows the decay rate of the velocity within the ballistic regime $\gamma_v$. Panels (c) and (e) are the mean bright molecular fraction and coherence magnitude averaged over the entire ballistic regime, respectively, and panels (d) and (f) are the corresponding decay rates over the ballistic regime. All data is averaged over 100 disordered realizations, and all parameters used here are identical to the ones used in Fig. \ref{fig:velo_tau}. Shaded regions in panel (b) indicate the sensitivity of the extracted velocity decay rate to the choice of fitting window. Shaded regions in panels (c)–(f) represent pointwise $95\%$ bootstrap confidence intervals obtained by resampling entire disorder realizations.
    }
    \label{fig:DecayRates}
\end{figure}

 Figures \ref{fig:DecayRates} (c) and (e) show the time-averaged light--matter coherence and active bright population, respectively, calculated using Eqs. (\ref{time-averaged coherence}) and (\ref{time-averaged bright population}), with $I$ spanning the entire ballistic regime. The local maxima of both quantities as functions of $\tau$ coincide with those of the ballistic velocity in panel (a). Together with the excitonic spread current decomposition, these coincident maxima suggest that the persistence-time dependence of the ballistic velocity is largely governed by the preservation of bright population and light--matter coherence.

\par Panels (d) and (f) of Fig. \ref{fig:DecayRates} show the decay rates computed for the light--matter coherence and bright population decay. The rates are determined through an exponential fitting of the discrete time series given by computing Eqs. (\ref{time-averaged coherence}) and (\ref{time-averaged bright population}) over time intervals given by each consecutive Rabi period within the ballistic regime, giving Rabi-averaged measures of light matter coherence and bright populations. The fitted decay constants are then $\Gamma_{LM}(\tau)$ and $\Gamma_B(\tau)$. A similar decay fitting procedure is used on the excitonic spread data to produce $\gamma_v(\tau)$ in panel (b), giving the velocity decay rates (details given in the Supporting Information). Note that the computed $\Gamma_{LM}(\tau)$ and $\Gamma_B(\tau)$ produce minima at the $\tau$ values predicted by Eqs. (\ref{Gamma LM}) and (\ref{dark state transistion rate}), and that the same minima are present in the velocity decay rate. This suggests that our simple analytical models are able to capture the main physics of polariton phase and population relaxation, and shows that a change in velocity within the ballistic regime can be understood in terms of these factors. It is worth noting that the velocity decay computed only considers the ballistic regime, showing that there is measurable decrease of velocity even within the approximately linear ballistic envelope. Velocity decay at these early times could be relevant for experimental measurements of polariton transport velocity.

\begin{figure}[H]
    \centering
    \includegraphics[width=.75\linewidth]{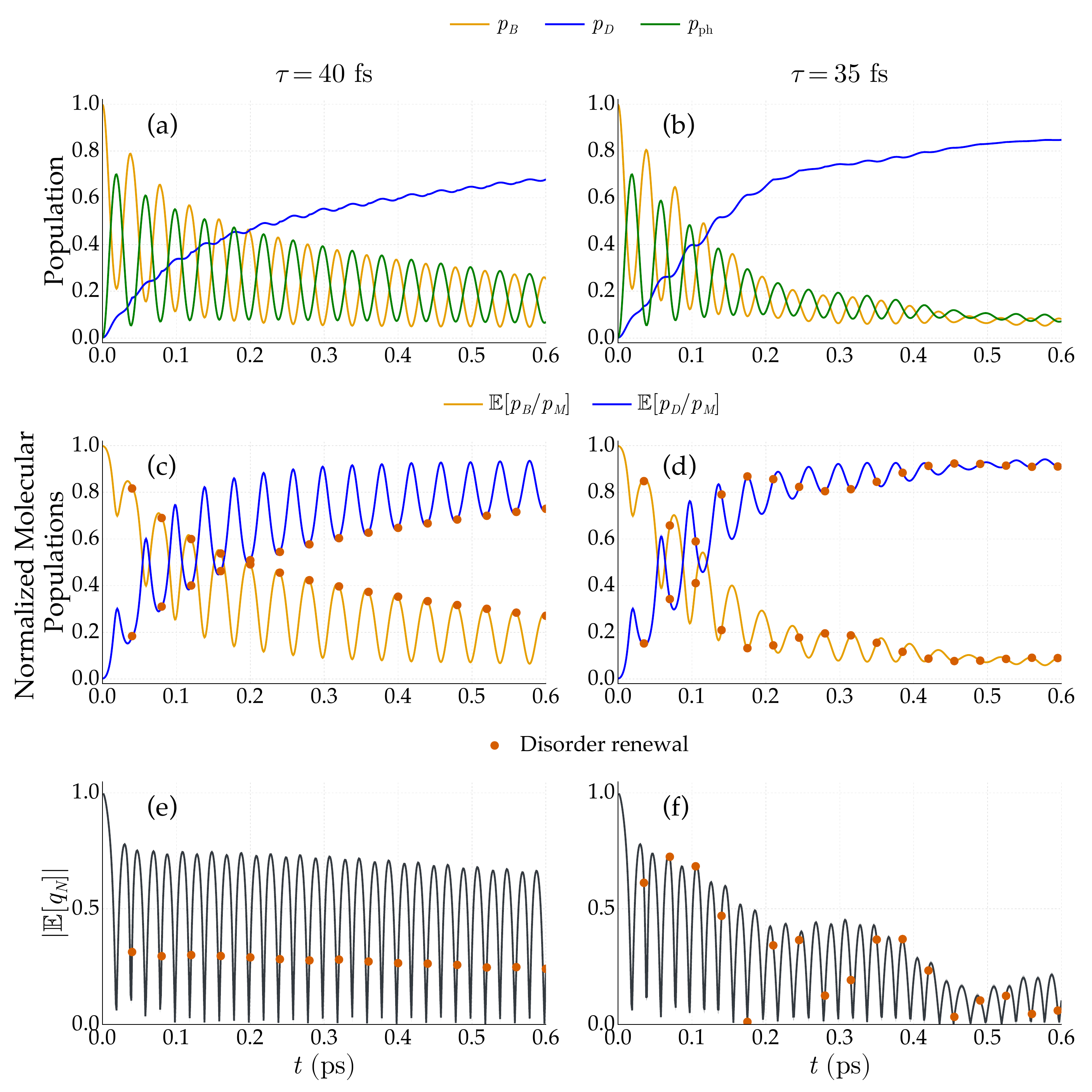}
    \caption{ Population and coherence dynamics for $N_M = 5000$ and $\sigma_M/\Omega_R = 15\%$, averaged over 100 independent disordered realizations. The left column shows $\tau = 40 $ fs, near the first Rabi-commensurate region, and the right column shows the nearby $\tau = 35 $ fs control. Panels (a) and (b) show the ensemble average bright ($p_B$), dark ($p_D$), and photonic ($p_\mathrm{ph}$) populations. In (c) and (d), solid curves are the average realization-wise conditional fractions, $\mathbb{E}[p_B/p_M]$ and $\mathbb{E}[p_D/p_M]$. Panels (e) and (f) show the magnitude of the average coherence quadrature $|\mathbb{E}[q_N]|$. Shaded bands around the solid curves are nonparametric $95\%$ bootstrap intervals for the corresponding ensemble averages. Orange markers in (c)-(f) denote the disorder renewal times $n\tau$. These panels show that the near Rabi-commensurate disorder renewal schedule preserves phase-aligned light--matter dynamics and molecular bright population relative to the nearby, off-resonant control.
    }
    \label{fig:Prob & Coherence}
\end{figure}

Figure \ref{fig:Prob & Coherence} illustrates the influence of resonant and off-resonant renewal frequencies on the light--matter dynamics. Panels (a)–(d) show the time evolution of the bright, dark, and photonic populations for $\tau=T_R$ and slightly off-resonant frequency with period $\tau \neq T_R$, while panels (e) and (f) show the absolute value of the normalized light–matter coherence quadrature.

In the off-resonant case (second column), disorder updates interrupt the coherent Rabi oscillations, leading to a decay of light--matter coherence and an increased transfer of population into dark states. This behavior is consistent with the suppression of ballistic velocity observed in Fig. \ref{fig:velo_tau}. In contrast, resonant disorder updates (first column) suppress the accumulation of these perturbations over successive Rabi cycles, preserving both the bright population and light–matter coherence, consistent with the enhanced persistence of ballistic transport.

\par A dynamical explanation for this resonance behavior is that when disorder updates occur near integer multiples of the Rabi period, the system has completed a full light--matter oscillation and the population has largely returned to the bright molecular states. This allows the disorder-induced bright-to-dark transition amplitudes accumulated throughout the Rabi cycle to approximately cancel, minimizing the net population lost into immobile dark states over the disorder persistence time. Simultaneously, light--matter decoherence is suppressed through a dynamical cancellation of the leading-order disorder-induced perturbations over each Rabi cycle, preserving coherent light--matter oscillations across successive disorder intervals. This preserves both the highly mobile bright population and their coherent evolution with light, leading to a preservation of ballistic velocity.

\subsection{Robustness to disorder renewal protocol}

\begin{figure}[h]
    \centering
    \includegraphics[width=.75\linewidth]{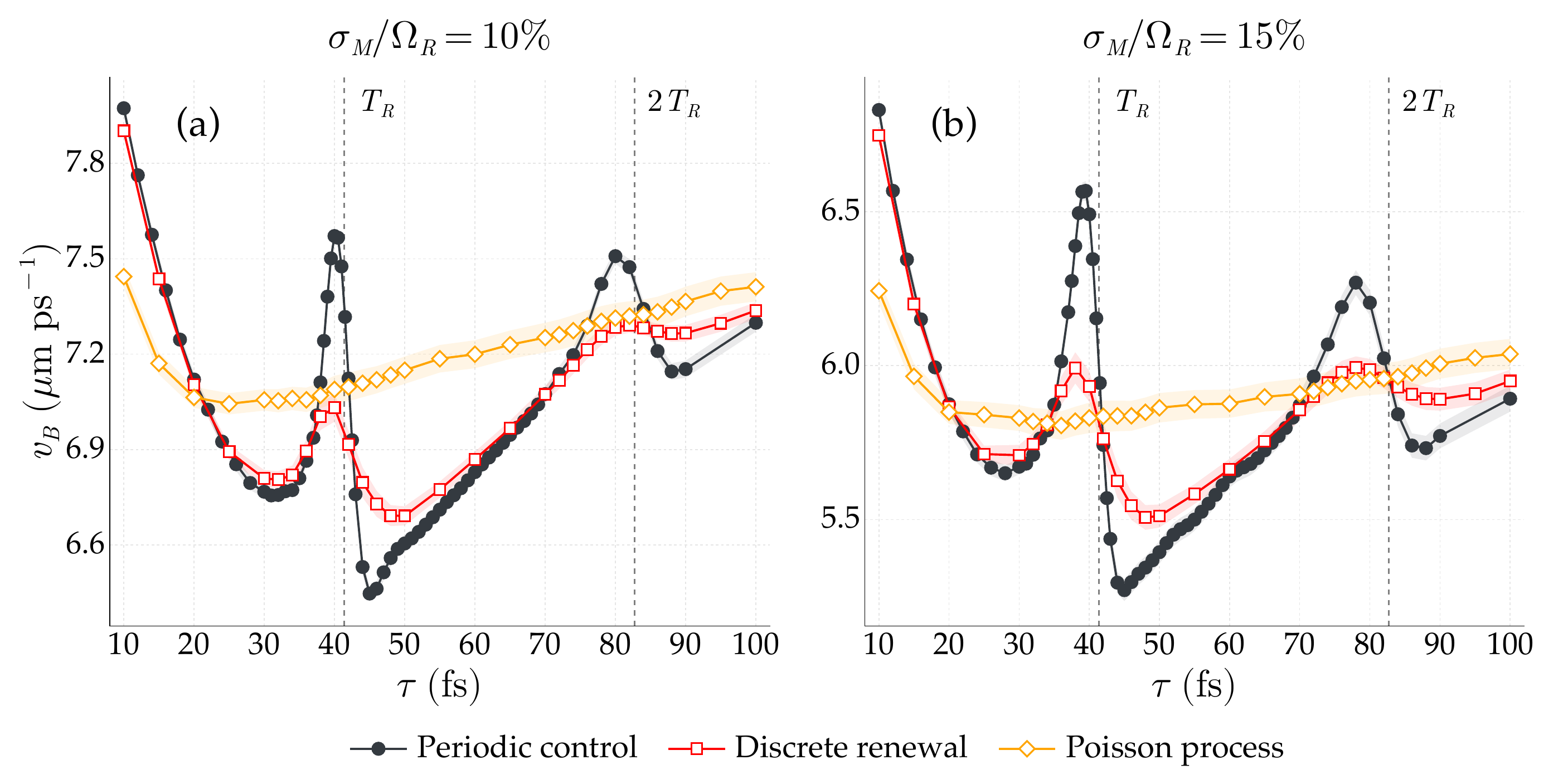}
    \caption{ $N_M = 5000$ disorder renewal protocol comparison for $\sigma_M/\Omega_R = 10\%$ (a) and $15\%$ (b). Curves show the average effective velocity computed through our fitting protocol for periodic disorder renewal (black circles), discrete renewal from a discrete Poisson distribution centered around $\tau$ (red squares), and a homogeneous Poisson process (orange diamonds). Shading displays the $95\%$ confidence interval for each average. Further numerical details can be found in the Supporting Information.}
    \label{fig:Phase Average}
\end{figure}

\par To examine the robustness of the observed protection of excitonic ballistic velocity at $\tau = nT_R$ under variations in the disorder protocol, we performed simulations with uncertainty in the disorder persistence time. First, we implemented a discrete renewal protocol in which each disorder renewal period is drawn from a discrete Poisson distribution with an average update period of $\tau$:
\begin{align}
    P_{\mathrm{disc}}(T=k\Delta t) = \frac{\lambda^k e^{-\lambda}}{k! (1 - e^{-\lambda})}, \hspace{.5cm} \lambda = \frac{\tau}{\Delta t}, 
\end{align}
where $T$ is the waiting time between disorder renewals, $k$ is a positive integer, $\Delta t = 1$ fs, and $P_{\mathrm{disc}}(0) = 0.$ Second, we implemented a homogeneous Poisson process that draws the waiting times from a exponential with the same average persistence time: 
\begin{align}
    P_{\mathrm{cont}}(T) = \frac{1}{\tau} e^{-T/\tau}, 
\end{align}
where $T$ is a positive real number. 
\par The homogeneous Poisson process simulates an environment that undergoes completely random, independent rearrangements at a constant average rate. Conversely, the discrete renewal process simulates an environment with similarly uncorrelated renewal periods constrained over a much narrower distribution \cite{Ravindranath2021}. Figure \ref{fig:Phase Average} shows that timing uncertainty reduces the maxima of the periodic controls. The discrete renewal curves retain the same periodic trends, but possess broader and less pronounced peaks near the resonance points $nT_R$. For the much wider homogeneous distribution, periodic control of the velocity is lost. This suggests that if there is some control over periodicity of perturbations, the overall trends reported here are likely to be robust, with the magnitude of excitonic ballistic velocity protection decreasing as the uncertainty in the timing of perturbations increases. 

\section{Summary and Conclusions}
\label{summary and conclusions}

\par We have developed a model of dynamical disorder in a polaritonic wire to investigate the effects of disorder strength and persistence  time on polariton-assisted excitonic energy transport. The employed periodic disorder renewal protocol reveals a resonance condition that protects the excitonic ballistic transport when the disorder persistence time $\tau$ is approximately a multiple of the Rabi period $T_R$. 

\par To understand that transport protection, we developed a microscopic treatment in terms of excitonic current modes. A singular-value decomposition of the light-matter coupling operator defines bright and dark molecular subspaces, while a separate decomposition of the spatial current operator identifies the channels that contribute most strongly to excitonic spreading. Reducing this description to elementary coherence and population models provides a concrete physical interpretation of the resonance between the environment fluctuations and Rabi oscillations. 

\par The current decomposition identifies two central factors governing short-time transport: 
phase matching of the current-carrying photon–bright coherence and the molecular population
available in bright states. Near Rabi-commensurate persistence times $\tau = n T_R$, both quantities are preserved more
effectively. Their time averages increase, and effective exponential fits over the ballistic observation
window give smaller normalized coherence and bright-population decay rates. These results support a common
microscopic picture in which disorder renewal synchronized with the Rabi cycle weakens dephasing
and bright-population loss, sustaining faster excitonic spreading.

\par The bright–dark population dynamics also support a picture in which dark molecular states
can replenish the light-coupled sector during transport, consistent with previous studies of dark-
state participation in polariton dynamics \cite{Xu2023, Engelhardt2022, Gonzalez-Ballestero2016, Ebbesen2016, Virgili2011}. In our SVD description, the dark subspace has
zero photonic content. Its connection to the transport-active channels is therefore mediated by
molecular bright–dark mixing, highlighting the role of molecular population exchange in sustaining polariton-assisted transport.  

\par Perfectly periodic disorder resampling is not required to retain the transport enhancement near the Rabi period: the enhancement remains observable under moderate timing fluctuations. More irregular timing washes out the sharp velocity peaks produced by periodic renewal.

\par The gradual decay of the ballistic velocity has potential implications for experimental measurements of polariton transport. Because the propagation velocity decreases over successive Rabi cycles, the extracted ballistic velocity may depend on the observation window, with early-time measurements capturing faster propagation than measurements over later intervals. 

\par Overall, our results identify the strength, timescale, and regularity of matter fluctuations as complementary ways to control polariton-assisted excitonic transport. Our current-mode description and reduced kinetic models provide a microscopic framework for understanding these effects and guiding the design of polaritonic materials that sustain efficient excitonic energy propagation.

\acknowledgments{R.F.R.
acknowledges support from NSF
CAREER Award No. CHE-2340746 and startup funds provided by Emory University.}

\bibliography{refs}%
\end{document}